%% file: MP012.tex
\documentclass[11pt,reqno]{amsart}
\usepackage{preprint}
\hypersetup{pdfauthor={Yuan Jiang, Zhongpu Qiu, Jiazhen Liu, Hongxia Hao and Xin-Ya Zhang},pdftitle={The thermodynamic limit of classical lattice dipoles in an applied field}}

\newcommand{\R}{\mathbb R}\newcommand{\Z}{\mathbb Z}\newcommand{\T}{\mathbb T}
\newcommand{\E}{\mathbb E}
\newcommand{\dd}{\mathrm d}\newcommand{\tr}{\operatorname{tr}}
\newcommand{\diag}{\operatorname{diag}}

\begin{document}
\title[The thermodynamic limit of classical lattice dipoles]{The thermodynamic limit of classical lattice dipoles in an applied field}
\author[Y. Jiang]{Yuan Jiang}
\address[Yuan Jiang]{School of Systems Science, Beijing Normal University, Beijing 100875, China}
\author[Z. Qiu]{Zhongpu Qiu}
\address[Zhongpu Qiu, corresponding author]{School of Systems Science, Beijing Normal University, Beijing 100875, China; Shanghai Artificial Intelligence Laboratory, Shanghai 200232, China}
\email[Zhongpu Qiu]{\href{mailto:slszqzp@outlook.com}{slszqzp@outlook.com}}
\author[J. Liu]{Jiazhen Liu}
\address[Jiazhen Liu, corresponding author]{Research Institute of Intelligent Complex Systems, Fudan University, Shanghai 200433, China}
\email[Jiazhen Liu]{\href{mailto:liujiazhen@fudan.edu.cn}{liujiazhen@fudan.edu.cn}}
\author[H. Hao]{Hongxia Hao}
\address[Hongxia Hao, corresponding author]{Shanghai Artificial Intelligence Laboratory, Shanghai 200232, China}
\email[Hongxia Hao]{\href{mailto:haohongxia@pjlab.org.cn}{haohongxia@pjlab.org.cn}}
\author[X.-Y. Zhang]{Xin-Ya Zhang}
\address[Xin-Ya Zhang, corresponding author]{Center for Interdisciplinary Studies and Department of Physics, School of Science, Westlake University, Hangzhou 310030, People's Republic of China}
\email[Xin-Ya Zhang]{\href{mailto:xinyazhang08@gmail.com}{xinyazhang08@gmail.com}}
\date{}
\begin{abstract}
For classical spins of fixed length on $\Z^3$ interacting through the bare dipole--dipole potential, we prove the existence of the thermodynamic limit in open ellipsoids at every positive temperature and in every uniform applied field. A single shape-independent bulk pressure determines the limiting free energy of every ellipsoid. Its convex conjugate gives the bulk cost of magnetization, and the demagnetizing tensor gives the shape-dependent quadratic term. The empirical magnetization satisfies a full large-deviation principle with a unique equilibrium value, and the limiting free energy is continuously differentiable in the applied field. The proof isolates the uniform spin mode in the finite-volume Hamiltonian. To obtain the fluctuation lower bound at phase coexistence, we arrange blocks sampled from ergodic phases into macroscopic divergence-free profiles.
\end{abstract}
\maketitle
\preprintcontents
\input{sections/model}
\input{sections/kernel}
\input{sections/stationary}
\input{sections/pressure}
\input{sections/shell}
\input{sections/thermodynamics}
% Acknowledgments, funding, and competing interests may be supplied by the authors.
\preprintdeclarations
\noindent\textbf{Data and code availability.} This theoretical study generated and analyzed no empirical datasets. The formal proofs are part of the MP-012 Lean development.

\smallskip\noindent\textbf{Use of AI tools.} Large language model agents assisted with the mathematical derivations, the Lean formalization, and the drafting and cross-checking of the manuscript. The authors take responsibility for the content.

\preprintbibliography{MP012}
\end{document}

%% file: sections/model.tex
\section{The open sample and its thermodynamic limit}\label{sec:model}

The dipole interaction in three dimensions decays as the inverse cube of the distance. Its angular average vanishes, but its absolute lattice sum diverges. The field produced by a uniform polarization can therefore depend on the shape of a macroscopic sample. At zero applied field, Griffiths proved that the bulk free energy of classical and quantum lattice dipoles is independent of shape~\cite{Griffiths1968}. Banerjee, Griffiths, and Widom extended the zero-field result to several dipolar fluids and solids. For an applied field they conjectured that the shape dependence enters through the internal field and an explicit demagnetizing energy~\cite{BGW1998}. Lebowitz posed the problem of deriving the shape-dependent free energy in a nonzero field both for lattice dipoles and for hard-core dipoles in the continuum~\cite{Lebowitz2022}. We treat the lattice case for classical dipoles of fixed length on $\Z^3$, in open samples obtained by dilating a fixed ellipsoid.

A different observable detects low-temperature order in lattice dipoles. Fr\"ohlich and Spencer proved long-range order for discrete lattice dipoles and proposed a spin-wave bound for continuously oriented dipoles~\cite{FrohlichSpencer1981}. Giuliani proved this bound and established orientational long-range order in dimension three and higher~\cite{Giuliani2009}. His order parameter uses a staggered sign for each spin component. The applied field considered here couples to the uniform magnetization.

\subsection{Finite-volume conventions}
Fix a spin radius $d>0$, an inverse temperature $\beta>0$, a coupling $g\geq0$, and a one-site energy $u_0\in\R$. Each spin $s_x$ takes values on $S_d^2=\{s\in\R^3:|s|=d\}$ with normalized surface measure $\sigma_d$. For a nonempty finite $\Lambda\subset\Z^3$ write $V=|\Lambda|$, $M_\Lambda=V^{-1}\sum_{x\in\Lambda}s_x$ and $\sigma_\Lambda=\sigma_d^{\otimes\Lambda}$. The interaction tensor and the open-sample Hamiltonian are
\begin{equation}\label{eq:bare}
 T(0)=0,\quad T(z)=\frac{I}{|z|^3}-\frac{3zz^{\mathsf T}}{|z|^5}\ (z\ne0),\qquad
 H_\Lambda=u_0V+\frac{g}{2}\sum_{x,y\in\Lambda}s_x\cdot T(x-y)s_y .
\end{equation}
The sum runs over all ordered pairs $(x,y)\in\Lambda^2$. The diagonal vanishes, and the factor $1/2$ counts the interaction of each distinct pair once. In a uniform physical field $E\in\R^3$, the Gibbs law has density $Z_{\Lambda,E}^{-1}\exp[-\beta(H_\Lambda-VE\cdot M_\Lambda)]$ with respect to $\sigma_\Lambda$. Its free energy per site is $f_{\Lambda}(E)=-(\beta V)^{-1}\log Z_{\Lambda,E}$.

% MP012.spherePrior_eq_normalized_hausdorffMeasure; MP012.surfaceGeometryConclusions
% MP012.unitSpherePrior_apply; MP012.spherePrior_eq_of_orthogonalInvariant
Equivalently, one obtains $\sigma_d$ by scaling the direction of a uniform point in the unit ball. Stereographic charts give positive finite Hausdorff area on the sphere. The direction law and the normalized area are both orthogonally invariant. Averaging over balls of a common radius and letting that radius decrease to zero gives uniqueness of the invariant probability.

Let $D=U\diag(a_1,a_2,a_3)B_1$ with $a_i>0$, $U$ orthogonal, and $B_1$ the open Euclidean unit ball. Our samples are $\Lambda_L=\Z^3\cap LD$ for real $L>0$, and $V_L=|\Lambda_L|$. Put $a_*=a_1a_2a_3$ and $\Delta(t)=\sqrt{\prod_j(t+a_j^2)}$. We divide Osborn's ellipsoidal demagnetizing factors by $4\pi$ to normalize their sum to one~\cite{Osborn1945}. In physical coordinates the tensor is
\begin{equation}\label{eq:demag}
 n_i=\frac{a_*}{2}\int_0^\infty\frac{\dd t}{(t+a_i^2)\Delta(t)},\qquad
 N_D=U\diag(n_1,n_2,n_3)U^{\mathsf T} .
\end{equation}
The integrands are positive and their sum, including the factor $a_*/2$, is $-a_*(1/\Delta)'$. Its integral from zero to infinity is one, since $\Delta(0)=a_*$ and $1/\Delta(t)\to0$. Hence each integrand is integrable, $n_i>0$ and $\sum_i n_i=1$. In particular $N_D$ is positive definite and equals $I/3$ for a ball. The boundary of $D$ has zero volume, so the Riemann sums $V_L/L^3$ converge to $|D|>0$. For each fixed lattice vector $z$, translating $\Lambda_L$ by $z$ changes only sites between ellipsoids of scales $L\pm C_z$, by the triangle inequality in the ellipsoid norm. Thus $|(\Lambda_L+z)\mathbin\triangle\Lambda_L|/V_L\to0$. A sequence of finite sets with diverging cardinalities and this last property for every $z$ will be called a F\o lner sequence.

\subsection{One pressure for all shapes}
The reference system used to define the bulk pressure removes the empirical constant spin mode. Set $S(z)=T(z)+(4\pi/3)I\mathbf1_{\{z=0\}}$ and $c_0=u_0-2\pi gd^2/3$. For $v_x=s_x-M_\Lambda$ define the projected Hamiltonian and its dimensionless pressure at field $h\in\R^3$ by
\begin{equation}\label{eq:projected-model}
 H_\Lambda^{\mathrm{pr}}=c_0V+\frac{g}{2}\sum_{x,y\in\Lambda}v_x\cdot S(x-y)v_y,\qquad
 p_\Lambda(h)=\frac1V\log\int e^{-\beta H_\Lambda^{\mathrm{pr}}+Vh\cdot M_\Lambda}\,\dd\sigma_\Lambda .
\end{equation}
The partition functions are positive and finite by continuity on a compact product of spheres. The zero-field projected Gibbs law has density proportional to $e^{-\beta H^{\mathrm{pr}}_\Lambda}$, so every restricted partition integral is finite as well. For the empty set the partition function is one, and we assign zero to the mean and pressure. Every F\o lner sequence is eventually nonempty.

% MP012.openEllipsoidStatement; MP012.pressureConclusions; MP012.openThermodynamicConclusions
% MP012.ShapeVariational.internalFieldConclusions; MP012.zeroFieldAndContinuityConclusions
\begin{theorem}\label{thm:main}
Fix $d,\beta>0$, $g\ge0$, and $u_0\in\R$. For $Q_b=\{0,\ldots,b-1\}^3$, the bulk projected pressure $p(h)=\lim_{b\to\infty}p_{Q_b}(h)$ exists at every $h\in\R^3$. Every F\o lner sequence gives the same limit, which satisfies the stationary variational formula \eqref{eq:variational-pressure}. Put $p^*(v)=\sup_{h\in\R^3}\{h\cdot v-p(h)\}$. For every ellipsoid $D$ as above, uniformly on compact sets of physical fields,
\begin{equation}\label{eq:main-min}
 \lim_{L\to\infty}f_{\Lambda_L}(E)=f_D(E)=\min_{v\in\R^3}\Phi_{D,E}(v),\qquad
 \Phi_{D,E}(v)=\beta^{-1}p^*(v)+2\pi g\,v\cdot N_Dv-E\cdot v .
\end{equation}
The minimizer $m_D(E)$ is unique and $|m_D(E)|<d$. The law of $M_{\Lambda_L}$ in the open sample obeys a good large-deviation principle at speed $V_L$ with rate
\begin{equation}\label{eq:open-rate}
 I_{D,E}(v)=\beta\,[\Phi_{D,E}(v)-f_D(E)] .
\end{equation}
In particular $M_{\Lambda_L}$ converges in probability and in mean to $m_D(E)$, and $f_D$ is $C^1$ with $\nabla f_D(E)=-m_D(E)$. In zero field, $m_D(0)=0$ and $f_D(0)=-p(0)/\beta$. The same zero-field limits and rate function hold along any $L_n\to\infty$, $E_n\to0$.
\end{theorem}
A good large-deviation principle with rate $I$ means that $I\ge0$ is lower semicontinuous with compact sublevel sets, and that $V^{-1}\log\Pr(M\in B)$ has limit inferior at least $-\inf_B I$ for open $B$ and limit superior at most $-\inf_B I$ for closed $B$. We use $\log0=-\infty$ and $\inf\varnothing=+\infty$.

The proof starts by computing the action of the open-sample interaction on the constant spin mode. This gives the shape term in \eqref{eq:main-min}, with an error per site uniform in the spins. The entropy and correlation spectrum of stationary laws then give the same projected pressure for F\o lner sets and periodic cubes. When several ergodic laws maximize this pressure at one field, Section~\ref{sec:shell} arranges their blocks in a divergence-free profile to realize the prescribed magnetization.

%% file: sections/kernel.tex
\section{The lattice Green kernel and the ellipsoid row sum}\label{sec:kernel}

Identify $\T^3$ with $[-\pi,\pi]^3$ modulo $2\pi$ in each coordinate, and
write $\dd\kappa(k)=\dd k/(2\pi)^3$ for normalized Haar measure. For a
multiplier $f\in L^1(\T^3,\kappa)$, write $\check f(z)=\int_{\T^3}e^{ik\cdot z}f(k)\,\dd\kappa(k)$ for its inverse Fourier coefficient at $z\in\Z^3$.
Set
\[
  \lambda_j(k)=4\sin^2(k_j/2),\qquad \lambda=\sum_{j=1}^3\lambda_j,
  \qquad \omega(k)=(\sin k_j)_{j=1}^3.
\]
The lattice Green function and its dipole kernel are
\[
  G(z)=\int_{\T^3}\frac{e^{ik\cdot z}}{\lambda(k)}\,\dd\kappa(k),\qquad
  K(z)=\int_{\T^3}e^{ik\cdot z}\widehat K(k)\,\dd\kappa(k),
\]
where
\[
  \widehat K(k)=4\pi\frac{\omega(k)\omega(k)^{\mathsf T}}{\lambda(k)}\quad(k\ne0),
  \qquad \widehat K(0)=0.
\]
These are well-defined Lebesgue integrals. On the chosen box $\lambda(k)\ge
4|k|^2/\pi^2$, and $|\omega(k)|^2\le\lambda(k)$, so $1/\lambda$ is integrable
and $0\le\widehat K\le4\pi I$ as quadratic forms. For the coordinate unit
vectors $e_j$, put $D_j f(z)=(f(z+e_j)-f(z-e_j))/2$. Taking the
differences inside the integral gives $K_{ij}=-4\pi D_iD_jG$ at every site.

% MP012.greenConclusions
% MP012.GreenRemainder.integral_gaussianRegularizedNewton_eq_heatTail
% MP012.GreenRemainder.lowDifferenceSymbol_fourier_decay
% MP012.GreenRemainder.remainderEntryNorm_summable
% MP012.GreenRemainder.tsum_remainderKernel
\begin{proposition}\label{prop:green-split}
With $\delta_0(z)=\mathbf1_{\{z=0\}}$ and $\|B\|_{\mathrm e}=\sum_{i,j}|B_{ij}|$,
the contact-corrected kernel has the decomposition
\begin{equation}\label{eq:split}
 \begin{gathered}
  S(z)=T(z)+\tfrac{4\pi}{3}I\delta_0(z)=K(z)+R(z),\\
  \|R(z)\|_{\mathrm e}\le C(1+|z|)^{-5},\qquad
  \sum_{z\in\Z^3}R(z)=0.
 \end{gathered}
\end{equation}
Thus $\widehat R(k)=\sum_z e^{-ik\cdot z}R(z)$ is real and continuous.
The bounded symmetric multiplier $A=\widehat K+\widehat R$ satisfies
$A(0)=0$ and $S(z)=\int_{\T^3}e^{ik\cdot z}A(k)\,\dd\kappa(k)$.
\end{proposition}

\begin{proof}
Choose a smooth radial $\chi$ supported in $|k|<1$ and equal to one on
$|k|\le1/2$. For $f\in L^1(\R^3)$ and $x\in\R^3$, write
$f^{\vee}(x)=(2\pi)^{-3}\int_{\R^3}e^{ik\cdot x}f(k)\,\dd k$.
To identify the continuum term, for $\epsilon>0$ use
$e^{-\epsilon|k|^2}/|k|^2=\int_\epsilon^\infty e^{-t|k|^2}\,\dd t$.
The integral of the absolute value over $(k,t)$ is finite since
$\int_\epsilon^\infty t^{-3/2}\,\dd t<\infty$. The Gaussian integral gives
\[
 \left(\frac{e^{-\epsilon|k|^2}}{|k|^2}\right)^{\vee}(x)
   =\int_\epsilon^\infty\frac{e^{-|x|^2/(4t)}}{(4\pi t)^{3/2}}\,\dd t
   \ \longrightarrow\ G_0(x):=\frac{1}{4\pi|x|}\qquad(x\ne0),
\]
by the substitution $u=|x|^2/(4t)$ as $\epsilon\downarrow0$. At
$\epsilon=1$ the omitted integral on $(0,1)$ is $O(|x|^{-6})$, since
$e^{-u}\le 6u^{-3}$. The function $(e^{-|k|^2}-\chi(k))/|k|^2$ extends
smoothly through zero and is rapidly decreasing together with its derivatives.
Six integrations by parts in a coordinate with $|x_j|\ge |x|/\sqrt3$ now give
\[
  (\chi/|k|^2)^{\vee}(x)=G_0(x)+O(|x|^{-6})\qquad(|x|\ge1).
\]
At lattice sites this continuum transform equals the torus coefficient because
$\chi$ is supported inside the fundamental box. On the torus the smooth
periodic multiplier $(1-\chi)/\lambda$ has inverse coefficients of order
$O(|z|^{-6})$ by six periodic integrations by parts.

It remains to estimate the coefficient of
$h_{ij}(k)=\chi(k)\omega_i(k)\omega_j(k)(1/\lambda(k)-1/|k|^2)$.
Write $\chi(k)=\sum_{\ell\ge0}\psi(2^\ell k)$ for $k\ne0$, with
$\psi(u)=\chi(u)-\chi(2u)$ supported on $1/4\le |u|\le1$.
On this annulus, at scale $t=2^{-\ell}$,
\[
  \lambda(tu)=t^2 B(t,u),\qquad
  B(t,u)=\sum_j u_j^2\operatorname{sinc}^2(tu_j/2),
  \qquad \operatorname{sinc}(s)=\frac{\sin s}{s},\quad\operatorname{sinc}(0)=1.
\]
Here $B$ is bounded below uniformly for $0\le t\le1$, and
$(|u|^2-B(t,u))/t^2$ extends smoothly to $t=0$ by evenness and Taylor's
formula. Hence $1/\lambda(tu)-1/|tu|^2=(|u|^2-B)/(t^2 B|u|^2)$ has
uniformly bounded $u$-derivatives through order six. The product
$\omega_i(tu)\omega_j(tu)$ supplies $t^2$ with the same derivative bounds after
division by $t^2$. Changing variables $k=tu$ gives an absolute bound
$Ct^5$ on the contribution of this annulus. Six integrations by parts in a
largest coordinate of $z$ improve it to $Ct^5(t|z|)^{-6}$. Summing the
smaller bound on each side of $t|z|=1$ gives
$|\check h_{ij}(z)|\le C|z|^{-5}$ for $|z|\ge1$.

In the identity $K_{ij}=-4\pi D_iD_jG$, split $1/\lambda$ into
$\chi/|k|^2$, $(1-\chi)/\lambda$, and $\chi(1/\lambda-1/|k|^2)$. The last
term contributes $4\pi\check h_{ij}$. The centered differences use the four shifts
\[
 D_iD_j f(z)=\tfrac14\sum_{\epsilon_1,\epsilon_2=\pm1}
      \epsilon_1\epsilon_2 f(z+\epsilon_1e_i+\epsilon_2e_j).
\]
Each shift has length at most two, so the sixth-order errors in the first two
coefficients remain $O(|z|^{-6})$ after differencing. Thus
$K_{ij}(z)=-4\pi D_iD_jG_0(z)+O(|z|^{-5})$. In the Taylor polynomial at $z$,
the signed sum cancels the constant, linear, and cubic terms and retains
$\partial_i\partial_jG_0(z)$ from the quadratic term, also when $i=j$.
The fourth derivatives along the shifts are $O(|z|^{-5})$, which bounds the remainder.
Since $-4\pi\partial_i\partial_jG_0=T_{ij}$ away from zero, $R=S-K$
satisfies the claimed bound, increasing $C$ at the finitely many remaining
sites. In particular $R$ is absolutely summable, and its evenness makes its
uniformly convergent Fourier series real.

To evaluate the sum, reflections of the lattice force $\sum_z R(z)$ to be
diagonal, and coordinate permutations make its diagonal entries equal.
Indeed $T$ and $K$ both transform by conjugation under signed permutations.
The trace determines this scalar. Since $\tr T(z)=0$ at every site,
$\tr K(z)=4\pi\delta_0(z)-\tr R(z)$ is summable. Off the origin the trace
of $\widehat K$ equals
\[
 t_K(k)=4\pi-\pi\frac{\sum_j\lambda_j(k)^2}{\lambda(k)},
\]
because $\sin^2 k_j=\lambda_j-\lambda_j^2/4$. The quotient is bounded by
$\lambda(k)$, so $t_K$ extends continuously with $t_K(0)=4\pi$. Its inverse
coefficients are $\tr K(z)$ since a single frequency has Haar measure zero.
Their absolutely convergent Fourier series equals $t_K$ by uniqueness
(the difference is continuous and orthogonal to every trigonometric
polynomial). Evaluating at zero gives $\sum_z\tr K(z)=4\pi$. Thus the
contact contributes exactly the trace required for $\sum_zR(z)=0$.
The convention $\widehat K(0)=0$ now gives $A(0)=0$. Along any fixed unit
direction $w$, the formula for $\omega$ and $\lambda$ gives
$\lim_{t\downarrow0}A(tw)=4\pi ww^{\mathsf T}$.
\end{proof}

% MP012.EllipsoidRowSum.exists_pos_scaledTruncated_eq_demag
% MP012.EllipsoidRowSum.sphere_ratio_eq_demagFactor
\begin{lemma}\label{lem:ellipsoid-field}
For $x\in LD$ and $0<\epsilon<\operatorname{dist}(x,\partial(LD))$,
\begin{equation}\label{eq:ellipsoid-field}
 \int_{LD\setminus B(x,\epsilon)}T(x-y)\,\dd y
      =4\pi\bigl(N_D-\tfrac13 I\bigr).
\end{equation}
Here $T(r)=|r|^{-3}(I-3rr^{\mathsf T}/|r|^2)$ also denotes the continuum
tensor for $r\ne0$.
\end{lemma}

\begin{proof}
Use principal coordinates for the ellipsoid, with semiaxes $a_j>0$,
$\alpha_j=a_j^{-2}$, and $Q(y)=\sum_j \alpha_jy_j^2$. For a unit vector $w$ let
$r(w)>0$ be the distance from $x$ to the boundary along $w$. The roots of
$Q(x+rw)=L^2$ are $r(w)$ and $-r(-w)$, whence
$r(w)r(-w)=(L^2-Q(x))/Q(w)$. Write $\Theta(w)=I-3ww^{\mathsf T}$ and use
the surface area measure $\dd\sigma$ on $S^2$, with $\sigma(S^2)=4\pi$. Thus
$\dd\sigma/(4\pi)$ is the uniform probability measure. Radial integration gives
$\int_{S^2}\Theta(w)\log(r(w)/\epsilon)\,\dd\sigma(w)$. Since $\Theta$ is even and
$\int_{S^2}\Theta\,\dd\sigma=0$, pairing opposite directions reduces this to
$-\frac12\int_{S^2}\Theta(w)\log Q(w)\,\dd\sigma(w)$, independent of $x$.

The off-diagonal entries vanish by reflection. For $i\ne j$, invariance of
surface area under rotations gives zero for the integral of
$(w_i\partial_j-w_j\partial_i)(w_iw_j\log Q)$, hence
\[
 \int_{S^2}(w_i^2-w_j^2)\log Q\,\dd\sigma
   =2\int_{S^2}(\alpha_i-\alpha_j)\frac{w_i^2w_j^2}{Q}\,\dd\sigma .
\]
Summing in $j$ shows that the $i$th diagonal entry of the field is
$\int_{S^2} \alpha_iw_i^2/Q(w)\,\dd\sigma-4\pi/3$. The spherical average of
the degree-zero ratio $\alpha_iw_i^2/Q(w)$ equals its average on $\R^3$ with
density $\pi^{-3/2}e^{-|u|^2}$ by polar coordinates. Inserting
$1/Q(u)=\int_0^\infty e^{-tQ(u)}\,\dd t$ and taking the three Gaussian
integrals gives this average as
\[
  \frac12\int_0^\infty\frac{\alpha_i}{1+t\alpha_i}\prod_j(1+t\alpha_j)^{-1/2}\,\dd t
   =\frac{a_1a_2a_3}{2}\int_0^\infty
     \frac{\dd t}{(t+a_i^2)\sqrt{\prod_j(t+a_j^2)}}.
\]
This average is $n_i$ in \eqref{eq:demag}. Multiplying by the sphere area $4\pi$
and subtracting $4\pi/3$ gives the diagonal entry $4\pi(n_i-1/3)$.
Conjugating by $U$ gives \eqref{eq:ellipsoid-field} in the lattice frame.
\end{proof}

% MP012.EllipsoidRowSum.eventually_rowEntryNorm_small
% MP012.EllipsoidRowSum.full_kernel_row_sq_le
% MP012.EllipsoidRowSum.totalRowError_average_tendsto_zero
% MP012.abs_openIdentification_le
\begin{proposition}\label{prop:ellipsoid-rows}
Write $V=V_L$ and $m=M_{\Lambda_L}$. For $x\in\Lambda_L$ let
\[
 \Delta_x=\sum_{y\in\Lambda_L}S(x-y)-4\pi N_D
    =\sum_{y\in\Lambda_L}T(x-y)-4\pi(N_D-I/3).
\]
For each $0<c<1$, $\sup_{x\in\Lambda_{cL}}\|\Delta_x\|_{\mathrm e}\to0$ as
$L\to\infty$, and $V^{-1}\sum_{x\in\Lambda_L}\|\Delta_x\|_{\mathrm e}\to0$.
For every spin configuration,
\begin{equation}\label{eq:open-comparison}
 \left|H_{\Lambda_L}(s)-H^{\mathrm{pr}}_{\Lambda_L}(s)
      -2\pi gV\,m\cdot N_D m\right|
   \le \tfrac32 gd^2\sum_{x\in\Lambda_L}\|\Delta_x\|_{\mathrm e}=o(V).
\end{equation}
\end{proposition}

\begin{proof}
Let $C=[-1/2,1/2]^3$ in lattice coordinates. For $z\ne0$ define
$q(z)=T(z)-\int_{z+C}T(r)\,\dd r$, and set $q(0)=0$. The integral of $T$
on $C\setminus B(0,\epsilon)$ is zero for $0<\epsilon<1/2$ by signed
permutation symmetry and zero trace. Taylor expansion on $z+C$ cancels the
linear term by symmetry of the cube, and second derivatives of $T$ there
are $O(|z|^{-5})$ for large $|z|$. Thus $\|q(z)\|_{\mathrm e}\le
C_1(1+|z|)^{-5}$. Its sum is scalar by the same cubic symmetries and has
trace zero term by term, so $\sum_z q(z)=0$.

Write $p(y)=\sqrt{Q(U^{\mathsf T}y)}$ for the ellipsoid norm in physical
coordinates, $r_C=\max_{u\in C}p(u)$, and $\gamma=\max_{|u|=1}p(u)$.
The union $U_L=\bigcup_{y\in\Lambda_L}(y+C)$ lies between
$(L-r_C)D$ and $(L+r_C)D$ for $L>r_C$. Indeed each point belongs to a
unit lattice cube and its $p$-distance to the center is at most $r_C$.
Consequently $|U_L\mathbin{\triangle}LD|=O_D(L^2)$, where
$|\cdot|$ denotes volume here. For $x\in\Lambda_{cL}$ this difference is
at Euclidean distance at least $\rho=((1-c)L-r_C)/\gamma$ from $x$. Moreover
$|z|<\rho$ implies $x-z\in\Lambda_L$. For $L$ large choose $0<\epsilon<1/2$
small enough for \eqref{eq:ellipsoid-field} at $x$. Summing cell integrals
with this spherical exclusion gives the bare row minus
$\sum_{z\in x-\Lambda_L}q(z)$. Across the difference of the two domains
$\|T(x-y)\|_{\mathrm e}\le C_2\rho^{-3}$. Including the single contact in the
row and using $\sum_zq(z)=0$ gives the uniform interior estimate
\[
  \|\Delta_x\|_{\mathrm e}\le C_D L^2\rho^{-3}
     +\sum_{|z|\ge\rho}\|q(z)\|_{\mathrm e},\qquad x\in\Lambda_{cL}.
\]
The tail is $O(\rho^{-2})$ since a dyadic shell of radius $r\ge1$ has
$O(r^3)$ sites. Both terms tend to zero at fixed $c<1$.

For the remaining sites use the Fourier bound from \eqref{eq:split}. Put
$P_L(k)=\sum_{y\in\Lambda_L}e^{-ik\cdot y}$. The $(i,j)$ entry of the
full row is the inverse coefficient of $A_{ij}P_L$ at $x$. Bessel's
inequality for the lattice characters and $\int |P_L|^2\,\dd\kappa=V$ give
\[
 \sum_{x\in\Lambda_L}\left|\sum_{y\in\Lambda_L} S_{ij}(x-y)\right|^2
 \le \int_{\T^3}|A_{ij}P_L|^2\,\dd\kappa\le \|A_{ij}\|_\infty^2 V.
\]
Subtracting $4\pi N_D$ and summing the nine entries yields
$\sum_{x\in\Lambda_L}\|\Delta_x\|_{\mathrm e}^2\le C_D V$ by
Cauchy--Schwarz. The cube inclusions also give $V=|D|L^3+O_D(L^2)$.
The fraction of sites outside $cLD$ therefore tends to $1-c^3$.
Cauchy--Schwarz bounds their contribution to the mean error in the limit
superior by $C_D^{1/2}(1-c^3)^{1/2}$. Letting $c\uparrow1$ proves the
mean estimate.

Finally, the contact allows us to write $H_{\Lambda_L}$ with constant $c_0V$
and kernel $gS$ on the uncentered spins. Expanding the same form on
$v_x=s_x-m$ in $H^{\mathrm{pr}}_{\Lambda_L}$, using $S(-z)=S(z)^{\mathsf T}$
and $\sum_x s_x=Vm$, gives
\[
 H_{\Lambda_L}-H^{\mathrm{pr}}_{\Lambda_L}-2\pi gV\,m\cdot N_D m
   =g\sum_{x\in\Lambda_L}s_x\cdot \Delta_xm
      -\frac g2\sum_{x\in\Lambda_L}m\cdot \Delta_xm .
\]
Since $|s_x|=d$ and $|m|\le d$, the two sums give \eqref{eq:open-comparison}
uniformly in $s$.
\end{proof}

%% file: sections/stationary.tex
\section{Stationary laws, entropy, and projected energy}\label{sec:stationary}

Let $\rho$ be a translation-invariant probability law on
$\Omega=(S_d^2)^{\Z^3}$, with marginal $\rho_\Lambda$ on $\Lambda$. Write
$m_\rho=\E_\rho s_0$ and $C_{ij}(z)=\E_\rho[s_0^i s_z^j]$. These moments exist
because $|s_x|=d$. On $\T^3$ write $\chi_k(z)=e^{ik\cdot z}$ and let $\kappa$
be normalized Haar measure.

% MP012.exists_correlationSpectrum; MP012.StationarySpectrum.spectralEnergy_eq_of_isCorrelationSpectrum
\begin{proposition}\label{prop:raw-spectrum}
There is a unique finite complex matrix measure $\nu_\rho$ on $\T^3$ such that
$\nu_\rho(B)$ is Hermitian positive semidefinite for every Borel set $B$ and
\begin{equation}\label{eq:spectral}
 C_{ij}(z)=\int_{\T^3}\overline{\chi_k(z)}\,\nu_{\rho,ij}(\dd k),
 \qquad \tr\nu_\rho(\T^3)=d^2 .
\end{equation}
With $\tau_\rho=\tr\nu_\rho$, it has a density $W_\rho$ relative to $\tau_\rho$
that is Hermitian positive semidefinite of trace one almost everywhere. The
trace measure and this density up to $\tau_\rho$-null sets are determined by
\eqref{eq:spectral}.
\end{proposition}

\begin{proof}
Take $Q_b=\{0,\ldots,b-1\}^3$, $F_i(k)=\sum_{x\in Q_b}\chi_k(x)s_x^i$, and
$G_{b,ij}(k)=b^{-3}\E_\rho[\overline{F_i(k)}F_j(k)]$. These Gram matrices are
positive semidefinite. Character orthogonality and stationarity give
\[
 \int\overline{\chi_k(z)}\,G_{b,ij}(k)\,\dd\kappa(k)
 =\frac{|Q_b\cap(Q_b-z)|}{b^3}\,C_{ij}(z).
\]
In particular $\int\tr G_b\,\dd\kappa=d^2$. For $w\in\mathbb C^3$, the
positive measures $w^*G_bw\,\dd\kappa$ have mass at most $d^2|w|^2$ and hence
are weakly relatively compact. For fixed $z$ the missing fraction is
$|Q_b\mathbin\triangle(Q_b-z)|/(2|Q_b|)$, which tends to zero by the
F\o lner property. Thus the coefficient tends to $C_{ij}(z)$ for each pair
of indices. Every subsequential limit of the scalar measures has the same Fourier coefficients, so density
of trigonometric polynomials in $C(\T^3)$ gives a unique limit $\mu_w$.
Complex polarization with $w=e_i\pm e_j,e_i\pm i e_j$ now gives a weak limit
$\nu_{\rho,ij}$ for every entry. Thus $w^*\nu_\rho w=\mu_w$ is positive for
every $w$. Passing to the limit gives \eqref{eq:spectral}. Its Fourier
coefficients determine each complex entry measure uniquely.

Positivity gives $|\nu_{\rho,ij}(B)|^2\leq\nu_{\rho,ii}(B)\nu_{\rho,jj}(B)$,
so every entry is absolutely continuous relative to $\tau_\rho$. For the
matrix $W_\rho$ of Radon--Nikodym derivatives, positivity tested on a countable
dense set of complex vectors gives $W_\rho\succeq0$ almost everywhere, and
$\tr W_\rho=1$ there by definition of $\tau_\rho$. In any trace-one
representation the scalar measure is the trace of the same $\nu_\rho$, whence
the asserted independence of representation.
\end{proof}

The spectrum may have a part singular with respect to Haar measure. In
particular, a zero-frequency atom can survive even when the mean vanishes.
Take the constant configurations $s_x=a$ and $s_x=-a$ with
probability $1/2$ each, $|a|=d$. Then $m_\rho=0$ and
$\nu_\rho=aa^{\mathsf T}\delta_0$. Define the spectral energy by
\begin{equation}\label{eq:spectral-energy}
 e(\rho)=c_0+\frac g2\int_{\T^3}\tr[A(k)W_\rho(k)]\,\dd\tau_\rho(k).
\end{equation}
The trace is real since the factors are Hermitian. Diagonalizing $W_\rho$
bounds its absolute value by $\|A(k)\|_{\rm op}\tr W_\rho(k)=\|A(k)\|_{\rm op}$.
Thus the integral exists for every stationary law and
$|e(\rho)-c_0|\leq gd^2\|A\|_\infty/2$, where
$\|A\|_\infty=\sup_k\|A(k)\|_{\rm op}$. The value $A(0)=0$ gives the zero
atom no contribution to \eqref{eq:spectral-energy}.

% MP012.entropy_folner_limit; MP012.StationaryEnergy.stationaryProjectedEnergy_eq_windowSymbol; MP012.stationaryProjectedEnergy_tendsto
\begin{theorem}\label{thm:stationary-limits}
Write $D(\mu\Vert\eta)=\int\log(\dd\mu/\dd\eta)\,\dd\mu$ for relative
entropy when $\mu\ll\eta$, and set it to $+\infty$ otherwise. Put
$D_\Lambda(\rho)=D(\rho_\Lambda\Vert\sigma_\Lambda)$. Along every F\o lner sequence $(\Lambda_n)$, with
$V_n=|\Lambda_n|$, one has
\begin{align}
 \lim_{n\to\infty}\frac{D_{\Lambda_n}(\rho)}{V_n}
 &=\lim_{b\to\infty}\frac{D_{Q_b}(\rho)}{b^3}
 =\sup_{b\geq1}\frac{D_{Q_b}(\rho)}{b^3}=:s(\rho)\in[0,+\infty],
 \label{eq:entropy}\\
 \lim_{n\to\infty}\frac{1}{V_n}\E_\rho H_{\Lambda_n}^{\mathrm{pr}}
 &= e(\rho).\label{eq:projected-energy-limit}
\end{align}
\end{theorem}

\begin{proof}
For the entropy, fix the translation-invariant lexicographic order on $\Z^3$
and put $P=\{z:z<0\}$. For finite $B\subset P$ let
$c_B=D(\rho_{B\cup\{0\}}\Vert\rho_B\otimes\sigma_d)$ and $c=\sup_B c_B$.
The data-processing inequality under coordinate projection makes $c_B$
nondecreasing in $B$. The chain rule expresses the joint relative entropy as a sum of expected one-site conditional relative entropies~\cite{DupuisEllis1997}.
In increasing order, the sites preceding $x$, translated by $-x$, form
$(\Lambda-x)\cap P$. Stationarity therefore identifies the term at $x$
with $c_{(\Lambda-x)\cap P}$, giving the identity in $[0,+\infty]$
\[
 D_\Lambda(\rho)=\sum_{x\in\Lambda} c_{(\Lambda-x)\cap P}.
\]
Thus $D_\Lambda(\rho)/V\leq c$. For fixed $B$ and
$0<L<\infty$, each $x\in\Lambda$ with $x+B\subset\Lambda$ contributes at least
$\min(c_B,L)$. The fraction of the other sites is at most
$\sum_{z\in B}|\Lambda\mathbin\triangle(\Lambda-z)|/V$, which tends to zero.
The lower limit is therefore at least $\min(c_B,L)$. Taking the supremum over
$L$ and $B$ proves convergence even when $c=+\infty$. The cubes are F\o lner
and each cube entropy density is at most $c$, giving the supremum in
\eqref{eq:entropy}.

For the energy, fix nonempty $\Lambda$ and abbreviate $(\tau_\rho,W_\rho)$ by
$(\tau,W)$. Subtracting the empirical mean $M_\Lambda$ replaces the
character $\chi_q(x)$ by $u_x(q)=\chi_q(x)-a_\Lambda(q)$, where
$a_\Lambda(q)=V^{-1}\sum_{x\in\Lambda}\chi_q(x)$. In fact,
$\E_\rho[s_x^i s_y^j]=C_{ji}(x-y)$ by stationarity. Applying the centering in
both indices of \eqref{eq:spectral} gives
\[
 \E_\rho[v_x^i v_y^j]=\int\overline{u_x(q)}u_y(q)W_{ji}(q)\,\dd\tau(q).
\]
Insert this identity into \eqref{eq:projected-model} and use the Fourier
coefficients $S(x-y)=\int\chi_k(x-y)A(k)\,\dd\kappa(k)$ of
Proposition~\ref{prop:green-split}. The two site sums give a squared modulus,
so with
\[
 L_\Lambda(q,k)=\frac1V\left|\sum_{x\in\Lambda}
        \overline{\chi_k(x)}u_x(q)\right|^2,\qquad
 B_\Lambda(q)=\int L_\Lambda(q,k)A(k)\,\dd\kappa(k),
\]
we have the finite-volume identity
\begin{equation}\label{eq:stationary-window}
 \frac1V\E_\rho H_\Lambda^{\mathrm{pr}}=
 c_0+\frac g2\int\tr[B_\Lambda(q)W(q)]\,\dd\tau(q).
\end{equation}
Orthogonality gives
$\int L_\Lambda(q,k)\,\dd\kappa(k)=V^{-1}\sum_{x\in\Lambda}|u_x(q)|^2
=1-|a_\Lambda(q)|^2$, hence $\|B_\Lambda(q)\|_{\rm op}\leq\|A\|_\infty$.

Let $L_\Lambda^0(q,k)$ denote the same square with $\chi_q(x)$ in place of
$u_x(q)$. It has mass one and
\[
 \int\chi_k(z)L_\Lambda^0(q,k)\,\dd\kappa(k)
 =\chi_q(z)\frac{|\Lambda\cap(\Lambda-z)|}{V}.
\]
Along a F\o lner sequence these coefficients tend to $\chi_q(z)$, so
trigonometric approximation gives $L_\Lambda^0(q,\cdot)\dd\kappa\Rightarrow
\delta_q$. For $q\ne0$ choose $z$ with $\chi_q(z)\ne1$. Translating the sum
for $a_\Lambda(q)$ gives
$|1-\chi_q(z)|\,|a_\Lambda(q)|\leq|\Lambda\mathbin\triangle(\Lambda+z)|/V$,
hence $a_\Lambda(q)\to0$. Expanding the two squares and using
Cauchy--Schwarz gives
\[
 \int|L_\Lambda(q,k)-L_\Lambda^0(q,k)|\,\dd\kappa(k)
 \leq 2|a_\Lambda(q)|+|a_\Lambda(q)|^2,
\]
since $V^{-1/2}\sum_x\overline{\chi_k(x)}\chi_q(x)$ and
$V^{-1/2}\sum_x\overline{\chi_k(x)}$ both have $L^2(\kappa)$ norm one.
Consequently the centered measures also converge weakly to $\delta_q$ for
$q\ne0$. Outside any neighborhood of $q$ their mass tends to zero, while
inside a sufficiently small neighborhood $A$ differs arbitrarily little from
$A(q)$. Boundedness of $A$ then gives $B_\Lambda(q)\to A(q)$. At $q=0$ every
$u_x(0)=0$, so $B_\Lambda(0)=0=A(0)$ for every finite set. Dominated
convergence against the finite measure $\tau$ in \eqref{eq:stationary-window}
proves \eqref{eq:projected-energy-limit}.
\end{proof}

% MP012.specificEntropy_mixture; MP012.StationaryVariational.geometricCutoff; MP012.lowerSemicontinuous_specificEntropy
\begin{proposition}\label{prop:stationary-regularity}
In the local weak topology the stationary laws form a compact convex set with
the ergodic laws as its extreme points. The mean $m_\rho$ is continuous and
affine. Both $e(\rho)$ and $s(\rho)$ are affine and lower semicontinuous.
\end{proposition}

\begin{proof}
The configuration space is compact metrizable. The shift-invariance identities
on continuous cylinder functions are weakly closed, and the one-site spin is
continuous. This gives compactness, convexity, and the assertion for $m_\rho$.
For any continuous matrix field $Q$, the pairing
$\int\tr(QW_\rho)\,\dd\tau_\rho$ is continuous in $\rho$. For trigonometric
polynomials this follows from \eqref{eq:spectral} since the moments are
expectations of continuous local observables. Uniform approximation gives the
claim for $Q$ because all trace measures have mass $d^2$.

For the symbol of Section~\ref{sec:kernel}, put $t(k)=1-\lambda(k)/12\in[0,1]$
and define
\begin{equation}\label{eq:stationary-cutoff}
 \widehat K_n(k)=\frac{\pi}{3}\omega(k)\omega(k)^{\mathsf T}\sum_{j=0}^n t(k)^j,
 \qquad A_n=\widehat K_n+\widehat R .
\end{equation}
The geometric sum gives $\widehat K_n=(1-t^{n+1})\widehat K$ off zero,
and both sides vanish at zero. Thus $\widehat K_n\uparrow\widehat K$ in
positive semidefinite order at every $k$. Each $A_n$ is continuous since
$R$ is absolutely summable. Let $e_n$ denote \eqref{eq:spectral-energy} with
$A_n$ in place of $A$. Positivity of $W_\rho$, $g\ge0$, and monotone
convergence for the $\widehat K_n$ term give $e_n(\rho)\uparrow e(\rho)$.
Thus $e$ is a supremum of continuous functions. Affineness follows from
\eqref{eq:projected-energy-limit} and linearity of each finite-volume expectation.

% MP012.KLRegularity.klDiv_eq_iSup_continuous
Write $\ell(r)=r\log r-r+1$, with $0\log0=0$. For probabilities on a compact metric space $X$,
\[
 D(\mu\Vert\eta)=\sup_{f\in C(X;\R)}
 \left\{\int f\,\dd\mu-\int e^f\,\dd\eta+1\right\}.
\]
Optimizing over additive constants gives the logarithmic formula~\cite{DupuisEllis1997}.
If $\mu\ll\eta$, set $r=\dd\mu/\dd\eta$. Young's inequality gives $rf-e^f+1\le\ell(r)$.
Take $f_n=\log r$ on $e^{-n}\le r\le e^n$, $-(n+1)$ at zero, and zero elsewhere.
The dual integrands are nonnegative and converge to $\ell(r)$, so Fatou's lemma gives the reverse bound.
If $\eta(B)=0<\mu(B)$, the tests $n\mathbf1_B$ give divergence. Approximation in
$L^1(\mu+\eta)$ by continuous tests with the same bound preserves both integrals,
since the exponential is Lipschitz on the common range. The supremum
is therefore weakly lower semicontinuous in $\mu$, as is $s$ by \eqref{eq:entropy}.

% MP012.StationaryEntropy.klDiv_mixture_le; MP012.StationaryEntropy.mixture_klDiv_le
For a finite mixture $\rho=\sum_j t_j\rho_j$, omit zero weights. If some block marginal fails to be absolutely continuous with respect to $\sigma_\Lambda$, both $D_\Lambda(\rho)$ and $\sum_jt_jD_\Lambda(\rho_j)$ are infinite. Otherwise let $r_j$ be the marginal densities and $r=\sum_jt_jr_j$. Convexity of $\ell$ and the inequalities $r\ge t_jr_j$ give, pointwise,
\[
 \ell(r)\le\sum_jt_j\ell(r_j)\le\ell(r)-\sum_j t_jr_j\log t_j .
\]
Integration bounds the weighted block entropies between $D_\Lambda(\rho)$ and $D_\Lambda(\rho)-\sum_jt_j\log t_j$, since each $r_j$ integrates to one. Dividing by $V$ and taking the limit in \eqref{eq:entropy} gives affineness in $[0,+\infty]$.

Finally, any event invariant modulo $\rho$-null sets under every shift, with
probability strictly between zero and one, splits $\rho$ into two distinct
stationary conditional laws. Conversely, if an ergodic $\rho$ is a convex
combination of two stationary laws with positive weights, both have densities
relative to $\rho$. Each density is invariant under every shift almost surely
by stationarity, so its level sets have probability zero or one. It is constant
and integrates to one, proving extremality.
\end{proof}

%% file: sections/pressure.tex
\section{The projected pressure and its supporting fields}\label{sec:pressure}

In the projected pressure $p_\Lambda(h)$ of \eqref{eq:projected-model},
$h$ couples to the total spin $VM_\Lambda$ before centering. For a positive
integer $b$, let $Q_b=\{0,\ldots,b-1\}^3$, $V_b=b^3$, and let
$\Gamma_b=(2\pi/b)Q_b$ modulo $2\pi$ in each coordinate. The periodic
Hamiltonian uses the discrete Fourier kernel
\begin{equation}\label{eq:pressure-periodic-kernel}
 S_b^{\rm per}(z)=\frac{1}{V_b}\sum_{q\in\Gamma_b}
                 \cos(q\cdot z) A(q),\qquad A(0)=0.
\end{equation}
With $v_x=s_x-M_{Q_b}$ its energy is
$H_b^{\rm per}=c_0V_b+\frac g2\sum_{x,y\in Q_b}v_x^{\mathsf T}
S_b^{\rm per}(x-y)v_y$. Denote its pressure with the same prior and field
by $p_b^{\rm per}(h)$.

% MP012.pressureConclusions; MP012.projectedPressure_folner_tendsto
% MP012.periodicProjectedPressure_succ_tendsto; MP012.exists_variationalPressure_maximizer
\begin{theorem}[Common projected pressure]\label{thm:projected-pressure}
For every F\o lner sequence $(\Lambda_j)$ and the sequence of all positive
integer periods $b$, the limits exist and satisfy
\begin{equation}\label{eq:variational-pressure}
 \lim_{j\to\infty}p_{\Lambda_j}(h)
 =\lim_{b\to\infty}p_b^{\rm per}(h)
 =p(h)=\max_{\rho\ {\rm stationary}}
        \bigl\{h\cdot m_\rho-\beta e(\rho)-s(\rho)\bigr\}.
\end{equation}
Both limits are uniform for $h$ in each compact subset of $\R^3$. All
maximizers have finite specific relative entropy. The pressure is finite,
even, convex, and $d$-Lipschitz.
\end{theorem}

\begin{proof}
Write $\mathcal F_h(\rho)=h\cdot m_\rho-\beta e(\rho)-s(\rho)$, with value
$-\infty$ when $s(\rho)=\infty$. The stationary laws form a compact space
in the weak topology. By Proposition~\ref{prop:stationary-regularity},
$\mathcal F_h$ is upper semicontinuous. By \eqref{eq:spectral-energy},
$|e(\rho)|\le C_e:=|c_0|+gd^2\|A\|_\infty/2$. Hence
$\mathcal F_h\le d|h|+\beta C_e$, and the product prior, of entropy zero, gives
a finite lower bound. The maximum on the right of
\eqref{eq:variational-pressure} therefore exists and is finite. Call it
$p(h)$.

\smallskip\noindent\emph{Stationary marginals give the lower bounds.}
% MP012.FiniteVariational.value_le_log_partition; MP012.FiniteVariational.klDiv_tilted
For a continuous exponent $f$ on the compact spin space and a probability $\mu$, put $Z=\int e^f\,\dd\mu$. Testing the entropy formula of Proposition~\ref{prop:stationary-regularity} at $f-\log Z$ gives $\log Z\ge\int f\,\dd\gamma-D(\gamma\Vert\mu)$ for every trial law $\gamma$. The tilted law $e^f\mu/Z$ gives equality because its log density is $f-\log Z$.
Take the marginal $\rho_\Lambda$ of any
stationary $\rho$ with $s(\rho)<\infty$. Stationarity gives
$\E_{\rho_\Lambda}\sum_x s_x=V m_\rho$, so
\begin{equation}\label{eq:pressure-trial}
 p_\Lambda(h)\ge h\cdot m_\rho
 -\frac{\beta}{V}\E_{\rho_\Lambda}H^{\mathrm{pr}}_\Lambda
 -\frac1V D(\rho_\Lambda\Vert\sigma_\Lambda).
\end{equation}
Theorem~\ref{thm:stationary-limits} gives the limits $e(\rho)$ and
$s(\rho)$ of the normalized energy and entropy on every F\o lner
sequence. Thus $\liminf_{j\to\infty}p_{\Lambda_j}(h)\ge\mathcal F_h(\rho)$
for each such law. The marginal retains the two-site moments
$\E_{\rho_\Lambda}[s_x^i s_y^j]=C_{ij}(y-x)$ for $x,y\in\Lambda$.

For the periodic lower bound use the ordinary cube marginal $\rho_{Q_b}$.
Its entropy has the same limit, and its energy can be evaluated on the
actual grid. For $k\in\T^3$ set
\[
 w_b(k,q)=\left|\frac1{V_b}\sum_{x\in Q_b}e^{i(k-q)\cdot x}\right|^2,
 \qquad A_b^{\rm per}(k)=\sum_{q\in\Gamma_b}w_b(k,q)A(q).
\]
The discrete Fourier transform of the constant subtracted from each spin
is supported at $q=0$, where the multiplier is zero. Inserting the raw
correlation spectrum from \eqref{eq:spectral} in the remaining Fourier
quadratic form gives the exact identity
\begin{equation}\label{eq:periodic-window}
 \frac1{V_b}\E_{\rho_{Q_b}}H_b^{\rm per}
 =c_0+\frac g2\int_{\T^3}\tr\bigl(A_b^{\rm per}(k)W_\rho(k)\bigr)\,\dd\tau_\rho(k).
\end{equation}
Indeed the two site sums for frequency $q$ give the squared modulus in
$w_b$. Finite Fourier orthogonality gives $\sum_q w_b(k,q)=1$.
These weights concentrate at $k$. They factor into three one-dimensional
weights, and if $|e^{i(k_l-q_l)}-1|\ge\delta$, the $l$th factor is at
most $4/(b^2\delta^2)$ by the geometric-sum formula. Summing over that
coordinate and using unit mass in the other two bounds the mass outside
a fixed coordinate neighborhood by $12/(b\delta^2)$. Continuity of $A$ at
$k\ne0$ now gives $A_b^{\rm per}(k)\to A(k)$. At $k=0$ orthogonality gives
$w_b(0,q)=\mathbf1_{\{q=0\}}$ and hence $A_b^{\rm per}(0)=0$ for every $b$.
Since $\|A_b^{\rm per}\|_\infty\le\|A\|_\infty$, dominated convergence against
the finite trace measure proves convergence in \eqref{eq:periodic-window}
to $e(\rho)$, including when $\nu_\rho$ has an atom at the origin.
Using $H_b^{\rm per}$ in \eqref{eq:pressure-trial} and maximizing over
$\rho$ proves the periodic lower bound.

\smallskip\noindent\emph{An ordered approximation gives the upper bounds.}
The polynomial $\widehat K_n$ of \eqref{eq:stationary-cutoff} satisfies
$0\preceq\widehat K_n\preceq\widehat K_{n+1}\preceq\widehat K$
and $\widehat K_n(0)=0$. Let $J_n$ have Fourier symbol
$A_n=\widehat K_n+\widehat R$. The inverse Fourier coefficients of
$\widehat K_n$ have finite support. Keeping every coefficient of
$R$ gives $J_n\in\ell^1$ and $\sum_zJ_n(z)=A_n(0)=0$. Write $e_n$
for the stationary energy with symbol $A_n$ and $p_n$ for the maximum
with $e_n$ in place of $e$. The positive matrix measure $\nu_\rho$ gives
$e_n(\rho)\uparrow e(\rho)$. Each $e_n$ is continuous by absolute
summability and continuity of the two-site moments. Consequently the
cutoff objectives decrease to $\mathcal F_h$. To see that $p_n(h)\downarrow
p(h)$, put $a=\inf_n p_n(h)$. The closed sets of laws with cutoff
objective at least $a$ are nonempty, nested, and compact. A law in their
intersection has $\mathcal F_h\ge a$, whereas $p_n(h)\ge p(h)$ for each $n$.

For a finite nonempty $\Lambda$ let $p^{\rm o}_{\Lambda,n}$ be the pressure
of the uncentered Hamiltonian $c_0V+\frac g2\sum_{x,y\in\Lambda}
s_x^{\mathsf T}J_n(x-y)s_y$. Use the boundary sum
\begin{equation}\label{eq:pressure-boundary}
 \mathcal B_n(\Lambda)=\sum_{z\in\Z^3}\|J_n(z)\|_{\mathrm e}
       \frac{\#\{x\in\Lambda:x+z\notin\Lambda\}}{V}.
\end{equation}
For fixed $n$ it tends to zero on every F\o lner sequence by dominated
convergence. Replacing $A$ by $A_n$ decreases the centered quadratic
energy. In a finite sample this follows by integrating the Fourier
quadratic form of the zero extension of the centered spins against
$A-A_n\succeq0$. On the torus it follows from the same inequality at
every grid point. For the restricted $J_n$ the total absolute row-sum
error satisfies
\[
 \sum_{x\in\Lambda}\left\|\sum_{y\in\Lambda}J_n(x-y)\right\|_{\mathrm e}
 \le V\mathcal B_n(\Lambda),
\]
since each full row sums to zero and $J_n$ is even. In the difference of
the centered and uncentered quadratic forms there are two terms with one
constant spin factor and one with two. Each is bounded by
$d^2V\mathcal B_n(\Lambda)$ before multiplication by $g/2$.
For the periodic cutoff its kernel is the absolutely convergent sum
$\sum_{a\in\Z^3}J_n(z+ba)$ by discrete Fourier orthogonality. The
terms with $a\ne0$ have total entry norm at most $V_b\mathcal B_n(Q_b)$
after summing over the two sites, since for each $x$ the images of the
second site cover $\Z^3\setminus Q_b$ once. Each centered spin has
length at most $2d$, so this periodization costs at most
$2gd^2V_b\mathcal B_n(Q_b)$ in energy. Altogether,
\begin{align}
 p_\Lambda(h)&\le p^{\rm o}_{\Lambda,n}(h)
                 +\tfrac32\beta gd^2\mathcal B_n(\Lambda),\notag\\
 p^{\rm per}_b(h)&\le p^{\rm o}_{Q_b,n}(h)
                 +\tfrac72\beta gd^2\mathcal B_n(Q_b).
 \label{eq:pressure-comparison}
\end{align}
For the full kernel the sample projection can change the energy by order
$V$. For example, the matrix $\sum_{x,y\in Q_b}T(x-y)$ is scalar by signed
permutation symmetry and has zero trace, hence vanishes. A constant spin
configuration on $Q_b$ therefore has open energy $u_0V_b$ and projected
energy $c_0V_b$, differing by $2\pi gd^2V_b/3$. The boundary estimates
in \eqref{eq:pressure-comparison} use the zero row sum at each fixed
cutoff. The lower bound uses the projected energy limit itself.

\smallskip\noindent\emph{From blocks to general F\o lner sets.}
Take the Gibbs law $\gamma$ of the open cutoff on $Q_b$. Tile $\Z^3$
with independent copies of this entire block, then translate the tiling
by a uniform element of $Q_b$. The resulting stationary law $\rho$ has
$m_\rho=V_b^{-1}\E_\gamma\sum_{x\in Q_b}s_x$ and
\[
 s(\rho)\le V_b^{-1}D(\gamma\Vert\sigma_d^{\otimes Q_b}),\qquad
 \left|e_n(\rho)-V_b^{-1}\E_\gamma H^{\rm o}_{Q_b,n}\right|
      \le\tfrac12 gd^2\mathcal B_n(Q_b).
\]
For the entropy estimate a cube of side $Nb$ meets at most $(N+1)^3$
blocks in each translated tiling. Restriction contracts relative entropy,
block products add their entropies, and averaging over translations is
convex in the law. Divide by $(Nb)^3$ and let $N\to\infty$. For the
energy estimate absolute convergence expresses $e_n$ as the sum of the
expected bonds from the origin plus the contact term. The random
translation counts all bonds within a block with exactly their Gibbs
expectation per site. Bonds leaving that block have absolute contribution
at most the displayed boundary sum. The equality case of the finite
Gibbs inequality now yields
\begin{equation}\label{eq:pressure-block}
 p^{\rm o}_{Q_b,n}(h)\le p_n(h)+\tfrac12\beta gd^2\mathcal B_n(Q_b).
\end{equation}
Together with \eqref{eq:pressure-comparison} this gives the periodic
upper bound $p_b^{\rm per}(h)\le p_n(h)+4\beta gd^2\mathcal B_n(Q_b)$
for every $b\ge1$.

For a general $\Lambda$, let $U$ be the union of the tiles in a fixed
$b$-cube tiling that meet $\Lambda$. Adding the sites $U\setminus\Lambda$
changes the exponent in absolute value by at most $L_{n,h}|U\setminus\Lambda|$,
where $L_{n,h}=\beta(|c_0|+gd^2\sum_z\|J_n(z)\|_{\mathrm e})+d|h|$.
Indeed, summing the incident kernel norms with a new site as either
endpoint gives at most $2\sum_z\|J_n(z)\|_{\mathrm e}$ per added site. Deleting
the bonds between distinct tiles of $U$ then costs at most
$\frac12\beta gd^2|U|\mathcal B_n(Q_b)$, and the remaining partition
function factors over tiles. Integrating also the added spins against
their probability prior gives
\[
 p^{\rm o}_{\Lambda,n}(h)\le\frac{|U|}{V}
   \left(p^{\rm o}_{Q_b,n}(h)+\tfrac12\beta gd^2\mathcal B_n(Q_b)\right)
   +L_{n,h}\frac{|U\setminus\Lambda|}{V}.
\]
For fixed $b$, the excess fraction tends to zero along $\Lambda=\Lambda_j$,
since $U\subset\bigcup_{z\in Q_b-Q_b}(\Lambda+z)$. Using
\eqref{eq:pressure-comparison} and \eqref{eq:pressure-block}, first let
$j\to\infty$ and then $b\to\infty$ to bound the F\o lner limsup by
$p_n(h)$. The periodic limsup obeys the same bound. Letting
$n\to\infty$ completes both pointwise limits.

Finally $|m_\rho|\le d$ makes the variational maximum convex and
$d$-Lipschitz as a supremum of affine functions with bounded slopes.
Spin inversion preserves the prior and both Hamiltonians and reverses
the total spin, giving evenness. Each finite pressure has the same
Lipschitz bound by direct comparison of its two field exponents. A
finite net on a compact field set now upgrades both pointwise limits to
uniform convergence.
\end{proof}

\subsection{Magnetization at a supporting field}

% MP012.sphere_mgf; MP012.sphere_mgf_derivative
The one-spin log moment-generating function will control the boundary of the magnetization ball. For $h\ne0$ it is
\begin{equation}\label{eq:sphere-mgf}
 \psi(h)=\log\int_{S_d^2}e^{h\cdot s}\,\dd\sigma_d(s)
 =\log\frac{\sinh(d|h|)}{d|h|},\qquad \psi(0)=0 .
\end{equation}
Choose the polar axis along $h$. Integrating the normalized area over the
azimuth gives $\tfrac12\sin\theta\,\dd\theta$, so with $u=\cos\theta$ the
moment-generating function is $\tfrac12\int_{-1}^1 e^{d|h|u}\,\dd u$.
This uniform coordinate has moments $\E u^{2j}=1/(2j+1)$ and $\E u^{2j+1}=0$,
which also give \eqref{eq:sphere-mgf} by the exponential series.
% MP012.integral_inner_pow_even_unitSphere
Differentiation under the integral gives a continuous gradient, zero at the origin
and $[d\coth(d|h|)-1/|h|]h/|h|$ elsewhere.

We write $m\in\partial p(h)$ when $p(h')\ge p(h)+(h'-h)\cdot m$ for every $h'$.

% MP012.variationalPressure_conjugate_domain; MP012.exists_variationalPressure_supportingField
% MP012.StationaryEquilibrium.finite_phase_representation_of_isSubgradient
% MP012.exists_interior_equilibrium_phases
\begin{theorem}[Domain and equilibrium phases]\label{thm:pressure-phases}
The conjugate $p^*$ is proper, even, convex, and lower semicontinuous,
with $p^*(0)=-p(0)$ and
\begin{equation}\label{eq:pressure-domain}
 p^*(m)<\infty\quad\Longleftrightarrow\quad |m|<d.
\end{equation}
Every $m$ in this open ball has a supporting field $h\in\R^3$ with
$m\in\partial p(h)$. At any field $h$, $\partial p(h)$ is exactly the set
of stationary maximizing means in \eqref{eq:variational-pressure}. For
each $m\in\partial p(h)$ there are $1\le r\le4$ ergodic maximizing laws
$\rho_a$ at this same $h$ and weights $t_a>0$, $\sum_a t_a=1$, such that
\begin{equation}\label{eq:pressure-duality}
 m=\sum_{a=1}^r t_a m_{\rho_a},\qquad
 p^*(m)=h\cdot m-p(h)
       =\sum_{a=1}^r t_a\bigl(s(\rho_a)+\beta e(\rho_a)\bigr).
\end{equation}
There is an $\eta>0$ for which $|m_{\rho_a}|\le d-\eta$ for every $a$.
\end{theorem}

\begin{proof}
The one-site marginal obeys
$D(\rho_{\{0\}}\Vert\sigma_d)\le s(\rho)$, so the finite Gibbs inequality
gives $h\cdot m_\rho-s(\rho)\le\psi(h)$. Equality holds for the product
of the one-site law $e^{h\cdot s-\psi(h)}\sigma_d(\dd s)$. The bound on
$e$ therefore gives
\begin{equation}\label{eq:pressure-sphere}
 |p(h)-\psi(h)|\le\beta C_e,\qquad
 \psi(h)=d|h|-\log(2d|h|)+o(1)\quad (|h|\to\infty).
\end{equation}
If $|m|\ge d$, insert $h=t m/|m|$ and let $t\to\infty$. The objective
$h\cdot m-p(h)$ diverges even at $|m|=d$ because its lower bound
contains $\log(2dt)$. If $|m|<d$, \eqref{eq:pressure-sphere} implies
$p(h)-h\cdot m\to+\infty$ as $|h|\to\infty$. This continuous function
attains a minimum at a finite $h$, giving both finiteness and
$m\in\partial p(h)$. As a supremum of continuous affine functions of
$m$, $p^*$ is lower semicontinuous and convex. The field $h=0$ bounds
it below by $-p(0)$, and changing $h$ to $-h$ gives evenness of $p^*$.
Convexity and evenness of $p$ imply $p(h)\ge p(0)$, so $p^*(0)=-p(0)$.

Let $\mathcal E_h$ be the stationary maximizers and
$M_h=\{m_\rho:\rho\in\mathcal E_h\}$. The set $\mathcal E_h$ is a
nonempty compact face of the stationary laws. Compactness follows from
upper semicontinuity. Affineness of the mean, energy, and specific entropy
(Proposition~\ref{prop:stationary-regularity}) implies that if a
nontrivial mixture maximizes, both constituents maximize. The continuous
affine mean map gives a compact convex $M_h$. Every $u\in M_h$ is a
subgradient by testing the same maximizing law at every other field.
Conversely fix $m\in\partial p(h)$ and $v\in\R^3$. Choose a maximizer
$\rho_t$ at $h+tv$ for $t>0$. Then
\[
 p(h)+t v\cdot m\le p(h+tv)=\mathcal F_h(\rho_t)+t v\cdot m_{\rho_t},
 \qquad \mathcal F_h(\rho_t)\le p(h).
\]
Thus $v\cdot m\le v\cdot m_{\rho_t}$ and
$\mathcal F_h(\rho_t)\to p(h)$ as $t\downarrow0$. A weak limit point belongs
to $\mathcal E_h$ by upper semicontinuity. This gives
$v\cdot m\le\max_{u\in M_h}v\cdot u$ for every $v$, hence $m\in M_h$
by separation.

For each extreme point $u$ of $M_h$, its fiber in $\mathcal E_h$ is a
nonempty face, compact in the weak topology on measures. This face has
an extreme point by the Krein--Milman theorem~\cite{Phelps2001}.
That point is extreme among stationary laws by transitivity of faces and
is therefore ergodic by Proposition~\ref{prop:stationary-regularity}.
A compact convex subset of $\R^3$ is the convex hull of its extreme
points, and Carath\'eodory's theorem expresses each of its points as a
convex combination of at most four extreme points~\cite{Rockafellar1970}.
Lifting the extreme points in such a representation of $m$ gives
the laws in \eqref{eq:pressure-duality}. Since $m\in\partial p(h)$,
$h$ attains the supremum defining $p^*(m)$. Averaging the maximizing
identities $s(\rho_a)+\beta e(\rho_a)=h\cdot m_{\rho_a}-p(h)$ now
gives the stated cost.
% MP012.pressureConjugate_stationaryMean_le; MP012.norm_stationaryMean_lt_of_entropy_lt_top
For any law with $s(\rho)<\infty$, testing \eqref{eq:variational-pressure} on $\rho$ at every field gives $p^*(m_\rho)\le s(\rho)+\beta e(\rho)<\infty$.
By \eqref{eq:pressure-domain} each maximizing mean is therefore strictly inside the ball. Take $\eta=d-\max_a|m_{\rho_a}|>0$.
\end{proof}

%% file: sections/shell.tex
\section{Magnetization shells at phase coexistence}\label{sec:shell}

Fix a centered, oriented open ellipsoid $D$ and write
$\Lambda=\Lambda_L=LD\cap\Z^3$, $V=|\Lambda|$. Throughout this section
$L\to\infty$ through positive real values. For a field $f$ on $\Lambda$ put
$\bar f=V^{-1}\sum_{x\in\Lambda}f_x$ and $(P_\Lambda f)_x=f_x-\bar f$.
With $S_\Lambda=(S(x-y))_{x,y\in\Lambda}$ and the counting-measure inner
product, write
\[
 \mathcal Q_\Lambda(f)=\tfrac{g}{2}\langle f,S_\Lambda f\rangle,
 \qquad H^{\mathrm{pr}}_\Lambda=c_0V+\mathcal Q_\Lambda(P_\Lambda s),
 \qquad c_0=u_0-2\pi gd^2/3 .
\]
In \eqref{eq:projected-model} the kernel is the restriction of the
infinite-lattice convolution $S=K+R$ from \eqref{eq:split}. For every
finite $\Lambda$, zero extension, $\|\widehat K\|_\infty\le4\pi$, and
$R\in\ell^1$ give
\begin{equation}\label{eq:shell-operator}
 \|gS_\Lambda\|_{2\to2}\le a:=g\Big(4\pi+\sum_z\|R(z)\|\Big),
 \qquad |H^{\mathrm{pr}}_\Lambda|/V\le C_H:=|c_0|+2ad^2 .
\end{equation}
Here $\|R(z)\|$ is the matrix operator norm. The second estimate follows
from $|s_x-M_\Lambda|\le2d$.

\subsection{Phase profiles with vanishing interaction energy}

% MP012.DivergenceFreeProfiles.exists_ellipsoid_profile
\begin{lemma}\label{lem:shell-profile}
Let $\lambda_i\ge0$, $\sum_{i=1}^q\lambda_i=1$, $|m_i|\le d-\eta$ with
$\eta>0$, and $m=\sum_i\lambda_i m_i$. For every $\varepsilon>0$ there are
a potential $\Psi\in C_c^\infty(D;\R^3)$ and disjoint open sets
$D_i\subset D$ with boundaries of zero volume. Extend $\Psi$ by zero and
put $v=m+\nabla\times\Psi$, $f_i=|D_i|/|D|$. Then
\begin{gather*}
 v|_{D_i}=m_i,\qquad \sup_x|v(x)|\le d-\eta/2,\\
 |f_i-\lambda_i|<\varepsilon,\qquad 0\le1-\sum_i f_i<\varepsilon .
\end{gather*}
The profile is divergence-free, and its average over $D$ is $m$.
For its lattice samples $v_L(x)=v(x/L)$ one has
\begin{equation}\label{eq:shell-profile-energy}
 \bar v_L\longrightarrow m,\qquad
 V^{-1}\mathcal Q_\Lambda(P_\Lambda v_L)\longrightarrow0 .
\end{equation}
\end{lemma}

\begin{proof}
First split a constant value $a_0=t a_++(1-t)a_-$, $0<t<1$, in a bounded
open region $U$ on which the current field equals $a_0$. Choose a finite
union $G$ of open cubes with $\overline G\subset U$ and $|U\setminus G|$
arbitrarily small, by taking interior cubes of a sufficiently fine dyadic
grid. Take $0\le\chi\le1$ smooth, compactly supported in $U$ and equal to
one on a neighborhood of $\overline G$. Let $\Delta=a_+-a_-$, choose a
unit $n\perp\Delta$, and set $c=-n\times\Delta$, so $n\times c=\Delta$.

For $0<\gamma<\min(t,1-t)/4$, take a smooth nondecreasing step $J$ equal to
zero on $(-\infty,0]$ and to one on $[1,\infty)$. On $[0,1]$ define
\[
 \phi(s)=J((s-\gamma)/\gamma)-J((s-t-\gamma)/\gamma)-t
\]
and extend it periodically. With $F_0(s)=J((s-\gamma)/\gamma)$, a change
of variable gives
\[
 \int_0^1(F_0(s)-F_0(s-t))\,\dd s
 =\int_{1-t}^1 F_0(s)\,\dd s-\int_{-t}^0 F_0(s)\,\dd s=t .
\]
Thus $\phi$ has a bounded smooth periodic primitive $F$. The range of
$\phi$ is $[-t,1-t]$. Its two plateaus include $(2\gamma,t+\gamma)$,
where $\phi=1-t$, and $(t+2\gamma,1)$, where $\phi=-t$. Add the potential
$\tau\chi(x)F(n\cdot x/\tau)c$, with $\tau>0$. The resulting change of field is
\[
 \chi(x)\phi(n\cdot x/\tau)\Delta
 +\tau F(n\cdot x/\tau)\nabla\chi(x)\times c .
\]
The first term added to $a_0$ is a convex combination of $a_+$ and $a_-$.
The second has norm at most
$\tau\|F\|_\infty\|\nabla\chi\|_\infty|\Delta|$. In $G$ the two open
families of stripes just specified give the exact values $a_+$ and $a_-$.
Their boundaries lie in $\partial G$ and finitely many planes. For an
interval $J_0\subset(0,1)$, the volume of $G$ with
$n\cdot x/\tau\bmod 1\in J_0$ tends to $|J_0|\,|G|$. Indeed, on each line
parallel to $n$ every complete period has this fraction. On each interval
cut out by a cube the error in length is at most $2\tau$, and integration
over the bounded projection of the cubes proves the assertion. Taking
$|U\setminus G|$ and $\gamma$ small, then taking $\tau$ small, realizes
the two target volumes to any prescribed accuracy and bounds the norm
throughout $U$ by $\max(|a_+|,|a_-|)+\eta/2$.

Start with $m$ on $D$, split off $m_1$ against the barycenter of the
remaining phases, and repeat inside the exact open region of that
barycenter, with the remaining weights normalized. Each inserted potential
has compact support where the preceding field is constant. The norm bound
therefore stays $d-\eta/2$ at every stage. More explicitly, for a desired
absolute volume error $\eta_0$ in a region $U$, make the first split accurate to
$\eta_0/2$ and apply induction with error $\eta_0/2$ in the second region. Multiplying
the error in its volume by any normalized tail weight costs at most $\eta_0/2$.
For one phase use the whole current region and zero perturbation. Assign
the empty set to zero weights. Equal phase vectors may still be given
separate stripe labels.
Take $\eta_0=\varepsilon|D|/(q+1)$. Since the label sets are disjoint, the
uncovered volume is at most the sum of the $q$ absolute volume errors.
This gives both volume bounds. The sum of
the inserted potentials is smooth and compactly supported in $D$.
Its curl $w$ has zero divergence and integral zero, the latter by integration
of compactly supported first derivatives.

To compare the sampled field with a lattice curl, form $c_L$ from the
zero-extended samples $\Psi(x/L)$ using the central
differences $D^L_jf(x)=L(f(x+e_j)-f(x-e_j))/2$. For large $L$, $c_L$ is
supported inside $\Lambda$, since $\operatorname{supp}\Psi$ has positive
distance from $D^c$. Telescoping gives $\sum_xc_L(x)=0$. Bounded
second derivatives give $\sup_x|c_L(x)-w(x/L)|\le C_\Psi/L$ by the mean
value estimate. In particular $|\bar w_L|\le C_\Psi/L$ for $w_L(x)=w(x/L)$.
In Fourier variables $\widehat c_L(k)=iL \omega(k)\times\widehat{\Psi_L}(k)$,
where $\Psi_L(x)=\Psi(x/L)$ and $\omega(k)=(\sin k_j)_{j=1}^3$. For $k\ne0$
the Coulomb multiplier is $4\pi \omega(k)\omega(k)^{\mathsf T}/(4\sum_j\sin^2(k_j/2))$.
It annihilates $\widehat c_L(k)$ since the cross product is perpendicular
to $\omega(k)$, and $\widehat K(0)=0$. Thus $Kc_L=0$. Subtracting $c_L$ from
$P_\Lambda w_L$ in its Coulomb quadratic form gives
\[
 0\le V^{-1}\langle P_\Lambda w_L,K_\Lambda P_\Lambda w_L\rangle
 \le 4\pi(2C_\Psi/L)^2 .
\]
For the remainder, $w_L$ vanishes off $\Lambda$ and $\sum_zR(z)=0$.
With $B=\|w\|_\infty$ and $D_w=\|\nabla w\|_\infty$ we obtain
\begin{align*}
 \sup_x|(R*w_L)(x)|
 &\le\sum_z\|R(z)\|\min\{2B,D_w |z|/L\}=:r_L\longrightarrow0,\\
 V^{-1}|\langle P_\Lambda w_L,R_\Lambda P_\Lambda w_L\rangle|
 &\le (B+|\bar w_L|)\Big(r_L+|\bar w_L|\sum_z\|R(z)\|\Big).
\end{align*}
The first estimate subtracts $w(x/L)$ inside the convolution and uses
dominated convergence. In the second, $P_\Lambda w_L$ subtracts a constant
on $\Lambda$, and every restricted row sum is bounded by $\sum_z\|R(z)\|$. Since $P_\Lambda v_L=P_\Lambda w_L$ and
$\bar v_L=m+\bar w_L$, these estimates prove \eqref{eq:shell-profile-energy}.
\end{proof}

\subsection{The cost of correlated phase blocks}

On a cube $Q_b$ of $n=b^3$ sites, define for an ergodic stationary law $\rho$
\[
 a_b(\rho)=n^{-1}D(\rho_{Q_b}\Vert\sigma_{Q_b}),\qquad
 j_b(\rho)=n^{-1}\E_\rho\mathcal Q_{Q_b}(s-m_\rho).
\]
Here $D$ is relative entropy with the nonnegative sign, and $j_b$ omits
the constant $c_0$.

\begin{lemma}\label{lem:shell-block-cost}
For $s(\rho)<\infty$, $a_b(\rho)\to s(\rho)$ and
$j_b(\rho)\to e(\rho)-c_0$.
\end{lemma}

\begin{proof}
The convergence $a_b(\rho)\to s(\rho)$ is the cube entropy limit in
\eqref{eq:entropy}.

For the energy, let $U_z$ be the shift operators in $L^2(\rho)$.
The cube averages $n^{-1}\sum_{x\in Q_b}U_x$ are contractions. On a
difference $U_z g-g$, their norm is bounded by
$\|g\|_2\,|(Q_b+z)\mathbin\triangle Q_b|/n\to0$. The orthogonal
complement of the span of these differences consists of the functions
invariant under all shifts. Ergodicity makes them constants, since the
level sets of an invariant real function are invariant. Applying the
contraction bound on the closed span, coordinate by coordinate, gives
$\E_\rho|M_{Q_b}-m_\rho|^2\to0$. The two fields $s-m_\rho$ and
$P_{Q_b}s$ have $\ell^2$ norms at most $2d\sqrt n$, and their difference
has norm $\sqrt n\,|M_{Q_b}-m_\rho|$. Polarization and \eqref{eq:shell-operator}
give
\[
 \left|j_b(\rho)-\left(n^{-1}\E_\rho H^{\mathrm{pr}}_{Q_b}-c_0\right)\right|
 \le 2ad\,\E_\rho|M_{Q_b}-m_\rho|\longrightarrow0 .
\]
Equation~\eqref{eq:projected-energy-limit} gives
$n^{-1}\E_\rho H^{\mathrm{pr}}_{Q_b}\to e(\rho)$. This includes raw spectra
with a zero-frequency atom, since the projected window in
\eqref{eq:stationary-window} satisfies $B_{Q_b}(0)=A(0)=0$.
\end{proof}

% MP012.coexistence_shell_lower_bound
\begin{proposition}\label{prop:shell-lower}
For every $|m|<d$ and every $\delta>0$, the unnormalized zero-field shell
satisfies
\begin{equation}\label{eq:shell-lower}
 \liminf_{L\to\infty}\frac1V\log
 \int_{\{|M_\Lambda-m|<\delta\}}e^{-\beta H^{\mathrm{pr}}_\Lambda}\,\dd\sigma_\Lambda
 \ \ge\ -p^*(m).
\end{equation}
\end{proposition}

\begin{proof}
Theorem~\ref{thm:pressure-phases} gives a supporting field $h$ with
$m\in\partial p(h)$ and ergodic equilibrium laws $\rho_i$ at $h$.
They have finite specific entropy, and their means $m_i$ satisfy
$|m_i|\le d-\eta$ for a common $\eta>0$. Their weights $\lambda_i>0$, $1\le i\le q\le4$, sum to one
and give $m=\sum_i\lambda_i m_i$. Write $s_i=s(\rho_i)$ and
$e_i=e(\rho_i)$ for the phase costs in \eqref{eq:pressure-duality}.

Fix $\varepsilon>0$ and the resulting profile from Lemma~\ref{lem:shell-profile}.
For fixed $b$, tile $\Z^3$ by $bz+Q_b$, $z\in\Z^3$. A cube is good for
phase $i$ if all its sites lie in $LD_i$. Write $f_{i,L}$ for the fraction
of sites of $\Lambda$ in such cubes and $f_{0,L}=1-\sum_i f_{i,L}$ for
the exceptional fraction. Then $f_{i,L}\to f_i=|D_i|/|D|$. Indeed,
the union of the half-open continuum grid cells $b(z+[0,1)^3)/L$ of the
good cubes has volume $Vf_{i,L}/L^3$. Its indicator converges to
$\mathbf1_{D_i}$ off $\partial D_i$ because the cell diameter tends to
zero. These unions are uniformly bounded for large $L$, and
$V/L^3\to|D|$. In particular $f_{0,L}\to f_0=1-\sum_i f_i$.

% MP012.CoexistenceShell.exists_uniform_sphereTilt_entropy
Construct a trial law $Q$ on the spins in $\Lambda$. On each good
cube put an independent translated copy of the full marginal
$(\rho_i)_{Q_b}$. At an exceptional site the target mean $y=v_L(x)$
satisfies $|y|\le r=d-\eta/2<d$. By \eqref{eq:pressure-sphere},
$\psi(u)-r|u|\to+\infty$ as $|u|\to\infty$. Hence the continuous
function $\psi(u)-u\cdot y$ is coercive and has a minimizer $u_y$.
Differentiating the single-spin integral on the compact sphere gives
$\nabla\psi(u_y)=\int s\,e^{u_y\cdot s-\psi(u_y)}\,\dd\sigma_d(s)$.
The minimum condition makes this mean equal to $y$. Use the resulting
spherical tilts independently at the exceptional sites. Each tilt has
relative entropy $u_y\cdot y-\psi(u_y)\le C_\eta$ with the same finite
bound $C_\eta=\sup_u(r|u|-\psi(u))$. Thus $\E_Qs_x=v_L(x)$ at every site. Product additivity of relative entropy gives
\begin{equation}\label{eq:shell-trial-entropy}
 V^{-1}D(Q\Vert\sigma_\Lambda)
 \le\sum_i f_{i,L}a_b(\rho_i)+C_\eta f_{0,L} .
\end{equation}

Set $\xi_x=s_x-v_L(x)$. For each independent piece $B$ (a good cube or an
exceptional singleton), $\E_Q\sum_{x\in B}\xi_x=0$. Since $|B|\le n$
and $|\xi_x|\le2d$, independence gives
\begin{equation}\label{eq:shell-variance}
 \E_Q|\bar\xi|^2=V^{-2}\sum_B\E_Q\Big|\sum_{x\in B}\xi_x\Big|^2
 \le 4d^2 V^{-2}\sum_B|B|^2\le 4d^2 n/V .
\end{equation}
The mean--fluctuation cross term in $\E_Q\mathcal Q_\Lambda(P_\Lambda s)$
vanishes by linearity. In the unprojected quadratic form of $\xi$, all
cross terms between different pieces also have zero expectation. A good
cube contributes exactly $nj_b(\rho_i)$ by translation invariance. An
exceptional site contributes at most $2ad^2$ in absolute value by
\eqref{eq:shell-operator}. Finally, $\|P_\Lambda\xi\|_2\le\|\xi\|_2\le
2d\sqrt V$ and $\|P_\Lambda\xi-\xi\|_2=\sqrt V\,|\bar\xi|$. Consequently
\[
 V^{-1}\E_Q|\mathcal Q_\Lambda(P_\Lambda\xi)-\mathcal Q_\Lambda(\xi)|
 \le2ad\,\E_Q|\bar\xi|\le4ad^2\sqrt{n/V} .
\]
Together these estimates give
\begin{align}
 V^{-1}\E_Q H^{\mathrm{pr}}_\Lambda
 &\le c_0+V^{-1}\mathcal Q_\Lambda(P_\Lambda v_L)
       +\sum_i f_{i,L}j_b(\rho_i)\notag\\[-2pt]
 &\hspace{2em}{}+2ad^2 f_{0,L}+4ad^2\sqrt{n/V} .\label{eq:shell-trial-energy}
\end{align}
The second term tends to zero by \eqref{eq:shell-profile-energy}, with
the entire macroscopic profile held fixed. Also $M_\Lambda=\bar v_L+\bar\xi$,
so \eqref{eq:shell-profile-energy} and \eqref{eq:shell-variance} imply
$q_L=Q(\mathcal A_L)\to1$ for the shell event $\mathcal A_L=\{|M_\Lambda-m|<\delta\}$ by Chebyshev's inequality.

% MP012.CoexistenceShell.conditioned_klDiv_le; MP012.CoexistenceShell.integral_sub_klDiv_le_log_restricted
For large $L$, $q_L>0$. Let $Q^{\mathcal A}=Q(\,\cdot\mid\mathcal A_L)$. Apply the finite-mixture bound in Proposition~\ref{prop:stationary-regularity} to the split of $Q$ over $\mathcal A_L$ and its complement. Dropping the nonnegative complement term gives
\[
 q_L D(Q^{\mathcal A}\Vert\sigma_\Lambda)\le D(Q\Vert\sigma_\Lambda)+H_2(q_L),
 \qquad H_2(r)=-r\log r-(1-r)\log(1-r).
\]
Here $H_2(q_L)\to0$, and equality holds if $q_L=1$. The same split and \eqref{eq:shell-operator} give $|\E_{Q^{\mathcal A}}H^{\mathrm{pr}}_\Lambda-\E_Q H^{\mathrm{pr}}_\Lambda|/V\le2C_H(1-q_L)$.

Put $f=-\beta H^{\mathrm{pr}}_\Lambda$ and $Z_{\mathcal A}=\int_{\mathcal A_L}e^f\,\dd\sigma_\Lambda$. Since $Q^{\mathcal A}$ has finite entropy and is supported on $\mathcal A_L$, $\sigma_\Lambda(\mathcal A_L)>0$ and $Z_{\mathcal A}>0$. In the entropy bound of Proposition~\ref{prop:stationary-regularity}, take the bounded measurable test equal to $f-\log Z_{\mathcal A}$ on $\mathcal A_L$ and $-n$ on its complement. Its exponential integral is $1+e^{-n}\sigma_\Lambda(\mathcal A_L^c)$. Letting $n\to\infty$ gives $\log Z_{\mathcal A}\ge\E_{Q^{\mathcal A}}f-D(Q^{\mathcal A}\Vert\sigma_\Lambda)$.

Denote the left side of \eqref{eq:shell-lower} by $T_m(\delta)$. Taking
$L\to\infty$ with the profile and $b$ fixed in
\eqref{eq:shell-trial-entropy}--\eqref{eq:shell-trial-energy} now yields
\[
 T_m(\delta)\ge-\beta c_0-\sum_i f_i\bigl(a_b(\rho_i)+\beta j_b(\rho_i)\bigr)
                   -(C_\eta+2\beta ad^2)f_0 .
\]
The left side is the same for every $b$, so let $b\to\infty$ and apply
Lemma~\ref{lem:shell-block-cost}. Since $f_0<\varepsilon$ and
$|f_i-\lambda_i|<\varepsilon$, the resulting upper bound for
$-T_m(\delta)$ is at most
\[
 \sum_i\lambda_i(s_i+\beta e_i)
 +\varepsilon\Big(C_\eta+2\beta ad^2+\sum_i|s_i+\beta(e_i-c_0)|\Big).
\]
Here $\sum_i\lambda_i=1$ accounts for the full contact constant. The
coefficient of $\varepsilon$ depends only on the chosen phases and model.
Letting $\varepsilon\downarrow0$ and using \eqref{eq:pressure-duality} proves \eqref{eq:shell-lower}.
\end{proof}

\subsection{The projected large-deviation principle}

% MP012.projected_goodLDPAt
\begin{theorem}\label{thm:shell-projected-ldp}
Let $\mu_L$ be the law of $M_\Lambda$ for the zero-field projected Gibbs
measure. At speed $V$ it satisfies a good large-deviation principle on
$\R^3$ with rate
\begin{equation}\label{eq:projected-rate}
 J(m)=p^*(m)+p(0)=\sup_{h\in\R^3}\{h\cdot m-p(h)+p(0)\} .
\end{equation}
In particular, for each open $G\subset\R^3$ and closed $C\subset\R^3$,
\[
 \liminf_{L\to\infty}V^{-1}\log\mu_L(G)\ge-\inf_G J,
 \qquad
 \limsup_{L\to\infty}V^{-1}\log\mu_L(C)\le-\inf_C J .
\]
\end{theorem}

\begin{proof}
The choice $h=0$ gives $J\ge0$, and the supremum of continuous affine
functions is lower semicontinuous. By \eqref{eq:pressure-domain}, $J$ is
finite precisely on $|m|<d$. Each finite sublevel is therefore a closed
subset of the compact ball $\overline B(0,d)$.

For each $m\in G$ of finite rate choose $\delta>0$ with $B(m,\delta)\subset G$.
Dividing the shell integral in \eqref{eq:shell-lower} by the zero-field
partition function subtracts $p_\Lambda(0)\to p(0)$ from its scaled
logarithm. Taking the supremum of the resulting lower bounds over $m$
gives the open-set inequality, including the vacuous bound when $G$
contains no point of finite rate.

For the upper bound use the moment generating function
\[
 V^{-1}\log\int e^{Vh\cdot v}\,\dd\mu_L(v)
   =p_\Lambda(h)-p_\Lambda(0)\longrightarrow p(h)-p(0).
\]
The measures are supported on $\overline B(0,d)$. If
$C\cap\overline B(0,d)$ is empty their mass on $C$ is zero. Otherwise
fix any real $t<\inf_C J$. For each $v$ in this compact intersection
choose $h$ with $h\cdot v-p(h)+p(0)>t$. The open half-spaces defined by
these strict inequalities cover the intersection. On each such half-space
$U_h$, exponential Markov's inequality gives
\[
 V^{-1}\log\mu_L(U_h)
 \le -t-p(h)+p(0)+p_\Lambda(h)-p_\Lambda(0).
\]
A finite subcover of size $N$ costs at most $V^{-1}\log N$ beyond the
largest bound. The limit superior is therefore at most $-t$. Taking all
$t<\inf_C J$ includes the case $\inf_C J=+\infty$, with
$\log0=-\infty$ and $\inf\varnothing=+\infty$.
\end{proof}

%% file: sections/thermodynamics.tex
\section{The physical free energy and the response to a field}\label{sec:thermodynamics}

\subsection{The minimum and the internal field}
% MP012.ShapeVariational.conjugate_support_of_isCostMinimizer
% MP012.ShapeVariational.conjugate_eq_internalField_of_isCostMinimizer
% MP012.ShapeVariational.realShapeCost_quadratic_bound
Fix $D$ and $E$ and let $Q(v)=2\pi g\,v\cdot N_Dv$. The cost $\Phi_{D,E}$ in \eqref{eq:main-min} is lower semicontinuous, equals $+\infty$ for $|v|\ge d$, and is finite at zero. It therefore attains a finite minimum on the closed ball of radius $d$, at a point $m$ in its interior. Write
\begin{equation}\label{eq:internal}
 E_{\rm int}=E-4\pi g N_Dm,\qquad h=\beta E_{\rm int}.
\end{equation}
For $|v|<d$, compare $m$ with $m+t(v-m)$, $0<t<1$. Convexity bounds the increase of $p^*$ by $t[p^*(v)-p^*(m)]$. Expanding $Q$, dividing the minimum inequality by $t$ and sending $t\downarrow0$ gives
\[
 p^*(v)\ge p^*(m)+h\cdot(v-m).
\]
An equilibrium law at $h$ in \eqref{eq:variational-pressure} has a mean $w\in\partial p(h)$, so $p^*(w)=h\cdot w-p(h)<\infty$. Substitution of $w$ in the last inequality gives $p^*(m)\le h\cdot m-p(h)$, and the reverse inequality follows from the definition of $p^*$. Thus
\begin{equation}\label{eq:physical-support}
 m\in\partial p(h),\qquad p^*(m)+p(h)=h\cdot m .
\end{equation}
The phase representation in Section~\ref{sec:pressure} expresses $m$ as a convex combination of at most four means of ergodic equilibrium laws of finite specific relative entropy, all at this same internal field.

Adding back the quadratic term gives $\Phi_{D,E}(v)-\Phi_{D,E}(m)\ge Q(v-m)$ for every $v$, including points of infinite cost. For $g>0$ put $\kappa_D=4\pi g\min_i n_i>0$. The right side is at least $\kappa_D|v-m|^2/2$, so the minimum is unique. Applying the bound at $E,E'$ to each other's minimizers and adding gives
\begin{equation}\label{eq:response}
 \kappa_D|m-m'|^2\le (E-E')\cdot(m-m'),\qquad
 |m-m'|\le\kappa_D^{-1}|E-E'|.
\end{equation}
In particular the rate in \eqref{eq:open-rate} is bounded below by $\beta\kappa_D|v-m|^2/2$.

% MP012.ShapeVariational.eq_sphereMagnetization_of_isCostMinimizer
When $g=0$, the finite partition function factors and $p(h)=\psi(h)-\beta u_0$, with $\psi$ given by \eqref{eq:sphere-mgf}. Equation~\eqref{eq:physical-support} and differentiability of $\psi$ then fix the minimizer uniquely. In this case
\[
 m_D(E)=\nabla\psi(\beta E),\qquad f_D(E)=u_0-\beta^{-1}\psi(\beta E).
\]
Here and below $f_D(E)$ denotes the minimum in \eqref{eq:main-min}.

\subsection{From the projected law to the open sample}
% MP012.OpenThermodynamic.tendsto_log_laplace; MP012.openThermodynamicConclusions
Let $\mu_L$ denote the zero-field projected law of $M_{\Lambda_L}$, $J(v)=p^*(v)+p(0)$ its rate in \eqref{eq:projected-rate}, and $F(v)=\beta(E\cdot v-Q(v))$. Weight $\mu_L$ by $\exp(V_L F)$ and denote the resulting unnormalized measure by $\nu_L$. Equation~\eqref{eq:open-comparison} bounds the difference of the two microscopic exponents by $\beta\varepsilon_L$, with $\varepsilon_L/V_L\to0$. Consequently
\begin{equation}\label{eq:tilt-partition}
 \left|\log Z_{\Lambda_L,E}-V_L p_{\Lambda_L}(0)-\log\nu_L(\R^3)\right|\le\beta\varepsilon_L .
\end{equation}
For every Borel set $B\subset\R^3$, the physical probability $\Pr_{\Lambda_L,E}(M_{\Lambda_L}\in B)$ and $\nu_L(B)/\nu_L(\R^3)$ bound one another within a factor $\exp(2\beta\varepsilon_L)$. The integral over the inverse image of $B$ and the normalizing constant each contribute one error factor.

The projected large-deviation bounds give the Laplace limit on the closed spin ball $K=\overline B_d$. For a closed set $C$ with $C\cap K\ne\varnothing$, fix any real $t>\sup_{C\cap K}(F-J)$. At each $v\in C\cap K$ choose a real $a<J(v)$ with $F(v)-a<t$, also when $J(v)=+\infty$. By continuity of $F$ and lower semicontinuity of $J$, a small closed ball $B_v$ about $v$ satisfies $\sup_{B_v}F-a<t$ and $\inf_{B_v}J\ge a$. The closed-set upper bound for $\mu_L(B_v)$ thus bounds the upper exponent of $\nu_L(B_v)$ by $t$. Finitely many ball interiors cover $C\cap K$, giving the same bound for $\nu_L(C)$. Taking the infimum over $t$ covers even the case where the supremum is $-\infty$. If $C\cap K$ is empty then $\nu_L(C)=0$. For an open set $G$ and a finite-rate point $v\in G$, choose an open ball inside $G$ on which $F\ge F(v)-\eta$. The open-set lower bound gives a lower exponent at least $F(v)-J(v)-\eta$ for $\nu_L(G)$. Let $\eta\downarrow0$ and take the supremum over $v$. On the whole space the two bounds agree at
\[
 P=\max_v\{F(v)-J(v)\}=-\beta f_D(E)-p(0).
\]
Thus $V_L^{-1}\log\nu_L(\R^3)\to P$. Equation~\eqref{eq:tilt-partition} and the pressure limit give the physical limit in \eqref{eq:main-min}. Normalizing the open and closed bounds subtracts $P$ from the log probabilities, giving the rate $J+P-F=I_{D,E}$. The event comparison transfers both bounds to the physical law, including zero event masses. This rate is good by lower semicontinuity and compact support.

\subsection{Magnetization and the zero-field limit}
% MP012.ShapeVariational.freeEnergy_linearization_bound; MP012.zeroFieldAndContinuityConclusions
For every $r>0$, the compact subset $\{|v|\le d,\ |v-m_D(E)|\ge r\}$ has strictly positive rate infimum by uniqueness of the minimum (with infimum $+\infty$ for the empty set). The upper bound gives concentration. Since the mean distance from $m_D(E)$ is at most $r+2d\Pr(|M_{\Lambda_L}-m_D(E)|\ge r)$, the vector expectation converges as well. It is exactly the microscopic Gibbs expectation of $V_L^{-1}\sum_xs_x$ by pushforward.

Vary the field by $\delta E$ and compare the two minimizers in the two costs. The field term is linear in $E$, so
\[
 \big|f_D(E+\delta E)-f_D(E)+\delta E\cdot m_D(E)\big|
 \le |\delta E|\,|m_D(E+\delta E)-m_D(E)|.
\]
Continuity of $m_D$, from \eqref{eq:response} or the independent-spin formula, gives $\nabla f_D(E)=-m_D(E)$. Bounding the finite-volume field weight by $\exp(\beta V_Ld|\delta E|)$ in both directions makes $f_{\Lambda_L}$ and its limit $d$-Lipschitz. A finite net of a compact field set therefore upgrades pointwise convergence to uniform convergence there.

Evenness of $p^*$ and uniqueness give $m_D(0)=0$, hence $f_D(0)=p^*(0)/\beta=-p(0)/\beta$ for every shape. The zero-field fluctuation rate retains the shape term, $I_{D,0}(v)=J(v)+2\pi\beta g\,v\cdot N_Dv$. For $L_n\to\infty$ and $E_n\to0$, the finite-volume Lipschitz bound gives the same limiting free energy. On each event the Gibbs probabilities at $E_n$ and at zero bound each other within a factor $\exp(2\beta V_{L_n}d|E_n|)$. Its logarithm per site tends to zero, so the zero-field rate, concentration and both expectation limits hold on this joint sequence. This completes the proof of Theorem~\ref{thm:main}.

\subsection{Field response and scope}\label{sec:response-scope}
% MP012.ShapeVariational.minimizers_lipschitz
For $g>0$, \eqref{eq:response} bounds the change in magnetization per unit change of applied field by $(4\pi g\min_i n_i)^{-1}$. Thus even if the bulk pressure has several equilibrium means at one internal field, the applied field selects a unique mean that varies continuously with $E$. The bound depends on the weakest principal demagnetizing factor of the sample.

Fix $g>0$ and a dimensionless internal field $h$. For any $m\in\partial p(h)$, $p^*(m)=h\cdot m-p(h)$, and $p^*(v)\ge p^*(m)+h\cdot(v-m)$ for every $v$. For $E=\beta^{-1}h+4\pi g N_Dm$, substitution in \eqref{eq:main-min} gives $\Phi_{D,E}(v)-\Phi_{D,E}(m)\ge Q(v-m)$. Hence $m=m_D(E)$. Together with \eqref{eq:physical-support}, this identifies exactly the applied fields that produce the internal field $\beta^{-1}h$. On this set the magnetization obeys the affine response law
\begin{equation}\label{eq:fixed-internal-response}
 m_D(E)=(4\pi g N_D)^{-1}(E-\beta^{-1}h),\qquad
 E\in\beta^{-1}h+4\pi g N_D\,\partial p(h).
\end{equation}
If two ergodic equilibrium laws at $h$ have different means, changing their fractions sweeps out the segment between those means while the internal field stays fixed. Equation~\eqref{eq:fixed-internal-response} then gives the response along the corresponding segment of applied fields. For a singleton subdifferential the formula concerns only one applied field. For a lower-dimensional set of fields it determines only increments within that set. The existence of a field with distinct coexisting means remains an independent question for this model.

On the simple cubic lattice, signed coordinate permutations force the summed remainder to be scalar, and the trace fixes the contact correction. The longitudinal Fourier multiplier also annihilates the central-difference curl used for the phase profiles. Extending the result to a general Bravais lattice would require identifying the corresponding lattice tensor and checking the profile-energy cancellation. Adding a short-range exchange interaction changes the bulk phase energies. For a finite-range pair exchange, only bonds within its range of a block boundary can couple adjacent trial blocks, but its contribution within each block must also enter the pressure and shell estimates.

The ellipsoid enters through the spatially constant interior demagnetizing field of a uniform magnetization. For a nonellipsoidal sample that field can vary across the sample, so subtracting the mean can leave an extensive cross term with the magnetization profile. A shape law in that setting would have to control this coupling. In a mobile continuum model even the positions fluctuate, and near collisions require a specified short-distance interaction, such as a hard core. Extending the result to that model would also require estimates for joint density and orientation fluctuations in place of the fixed-site block construction.